\documentclass[11pt]{article}
\usepackage[margin=1in]{geometry}
\usepackage{amsmath, amsthm, amssymb, amsfonts}
\usepackage{thmtools}
\usepackage{thm-restate}
\usepackage[dvipsnames]{xcolor}
\usepackage{tikz-cd}
\usepackage{enumitem}
\newlist{romanenumerate}{enumerate}{1}
\setlist[romanenumerate]{label=(\roman*)}

\newtheorem{theorem}{Theorem}
\newtheorem{lemma}[theorem]{Lemma}
\newtheorem{corollary}[theorem]{Corollary}
\newtheorem{definition}[theorem]{Definition}

\title{Combinatorial Sparsification of Vietoris-Rips Filtrations}
\date{}
\author{Oliver Chubet \and Sharath Raghvendra \and Donald R. Sheehy}
\newcommand{\dist}{\mathrm{d}}

\newcommand{\e}{\varepsilon}
\newcommand{\ddim}{d}
\newcommand{\nbrs}{\mathrm{N}}

\newcommand{\clique}{\mathrm{clique}}
\newcommand{\R}{\mathbb{R}}
\newcommand{\Simp}{\textsf{Simp}}
\newcommand{\Graph}{\textsf{Graph}}
\newcommand{\Vect}{\textsf{Vect}}
\newcommand{\VR}{\textsf{VR}}
\newcommand{\parent}{\mathsf{T}}
\newcommand{\extR}{\overline{\R}}
\newcommand{\polylog}{\mathrm{polylog}}

\newcommand{\sparse}[1]{\widetilde{#1}}

\newcommand{\pdot}{\bullet}

\tikzcdset{
    boxedcd/.style={
        every matrix/.append style={
            draw=gray,
            thick,
            fill=lightgray!10!white,
            rounded corners,
            inner xsep=4pt,
            inner ysep=4pt,
            column sep=small,
            #1
        },
    },
}

\let\emph\relax
\DeclareTextFontCommand{\emph}{\bfseries\em}

\begin{document}
\maketitle

\begin{abstract}
This paper presents a general combinatorial framework for sparsifying clique filtrations such as the Vietoris-Rips filtration.
This allows for simple constructions of clique filtrations that provably approximate the full filtration.
We apply this framework to the common setting of linear-size approximations in doubling metrics, but more importantly, to metrics with no bound on the dimension.
For any metric, we get a $2\sqrt{3}$-approximation with only $O(n^{4/3})$ edges.
More generally, for any positive integer $k$, we get a $2^{k-1}\sqrt{2k-1}$-approximation with $O(kn^{\frac{2k}{2k-1}})$ edges and $O\left((kn^{\frac{2k}{2k-1}})^{\frac{p+1}{2}}\right)$ simplices up to dimension $p$.
We also present the first provable sparsification of the degree-Rips filtration.
It has essentially the same number of distinct simplices as in the one-parameter case and works for any finite metric measure space.
\end{abstract}

\section{Introduction}

The Vietoris-Rips filtration is a cornerstone of topological data analysis.
It is the first filtration described in several topological data analysis handbooks~\cite{dey2022computational,chazal2021tda,ghrist2008barcodes}.
It allows one to compute topological invariants of a metric space that are stable with respect to Gromov-Hausdorff distance.
The primary challenge is its size.
Even restricting our attention to one-dimensional persistence, one gets a simplicial complex with all possible triangles, so that $n$ points generate an $O(n^3)$ size complex.

Sheehy~\cite{sheehy2013linear} gave the first sparsification of the Vietoris-Rips filtration with formal guarantees, achieving $(1/\e)^{O(d)}n$ size and $(1+\e)$-approximation in spaces of bounded doubling dimension.
Dey, Fan, and Wang~\cite{dey2014computing} achieved similar guarantees for an approximation using simplicial map persistence.
Botnan~\cite{botnan14approximating} extended sparsification to \v{C}ech complexes in Euclidean space using nerves.
A more general nerve approach encompassing both Vietoris-Rips and \v{C}ech filtrations was later develped by Cavanna, Jahanseir, and Sheehy~\cite{cavanna2015geometric}.
Buchet, Chazal, Oudot, and Sheehy~\cite{buchet2016measures} introduced an approximation of the weighted Vietoris-Rips filtration for spaces of low doubling dimension.
In the Euclidean settings, Choudhary, Kerber, and Raghvendra gave 
an $O(d)$-approximation of size $2^{O(d\log d)}n$~\cite{choudhary2019permutahedron},
improving this to $2^{O(d)}n$ for a $2$-approximation when using the $L_\infty$-norm and $2d^{1/4}$-approximation in Euclidean space~\cite{choudhary2021rips},
and gave a $(1+\e)$-approximation to the \v{C}ech filtration of size $(1/\e)^{O(d)}n$ in constant dimensions~\cite{choudhary2019digitization}.

In this paper, we present a combinatorial approach to sparsifiying clique filtrations.
Avoiding geometric arguments allows for several simplifications in both the construction and analysis over previous methods.
The framework does not need to appeal to nerves of embeddings, nor singular homology, nor does it perturb the metric, nor use zig-zags.
It produces a clique filtration that can be used to approximate the Vietoris-Rips filtration.
The result can then be used with state-of-the-art persistence codes such as Ripser~\cite{ctralie2018ripser,bauer2021ripser} that are optimized for clique complexes.

\paragraph*{Our Contributions}
In Section~\ref{sec:sparsifier-framework}, we present the general approach to sparsify any clique filtration.
This section does not make any metric or geometric assumptions.
To define a sparsifier, it suffices to define a merge time for each point and a tree on the points.
Prior to the merge time of a point, it is \emph{active}.
At the merge time of a point, it is ``merged'' with its \emph{parent} in the tree.
This is accomplished by adding an edge to the parent and connecting all active neighbors to the parent.

The approximation factor of the resulting sparsifier is determined by two properties of the sparsifier called the distortion and the delay.
Intuitively, the distortion measures how much earlier some edges are added due to the merge process, and the delay measures how much later a representative of an edge appears due to the sparsification.
Different trees can result in different distortion or delay.

In Section~\ref{sec:sparsification-doubling-metrics} we construct a sparsifier in doubling metric spaces.
This is the standard setting for Vietoris-Rips sparsification.
The linear size $(1+\e)$-approximation matches previous methods asymptotically, but is substantially simpler to compute and analyze.

In Section~\ref{sec:sparsification-general-metrics} we give a randomized construction of a sparsifier for general metrics.
To our knowledge, this is the first non-trivial sparsification result in the absence of other hypotheses, such as bounded doubling dimension.
In this case, we get a $2\sqrt{3}$-approximation using only $O(n^{4/3})$ edges.
More generally, for a positive integer $k$, we get a $2^{k-1}\sqrt{2k-1}$-approximation using $O(n^{\frac{2k}{2k-1}})$ edges.

Finally, in Section~\ref{sec:sparse-degree-rips}, we extend the construction to metric measure spaces using the degree-Rips bifiltration.
This construction is closely related to hierarchical and density-based clustering methods such as DBSCAN~\cite{ester1996density} (see also~\cite{rolle2024stable}).
It is a bifiltration with one parameter controlling the scale and the other thresholding the mass.
We show how the same sparsifier framework from Section~\ref{sec:sparsifier-framework} applies directly to the degree-Rips case, giving the same sparsity guarantees as in the one-parameter with only a small loss in the approximation guarantee for any fixed mass threshold.

\begin{figure}[htbp]
    \centering
    \includegraphics{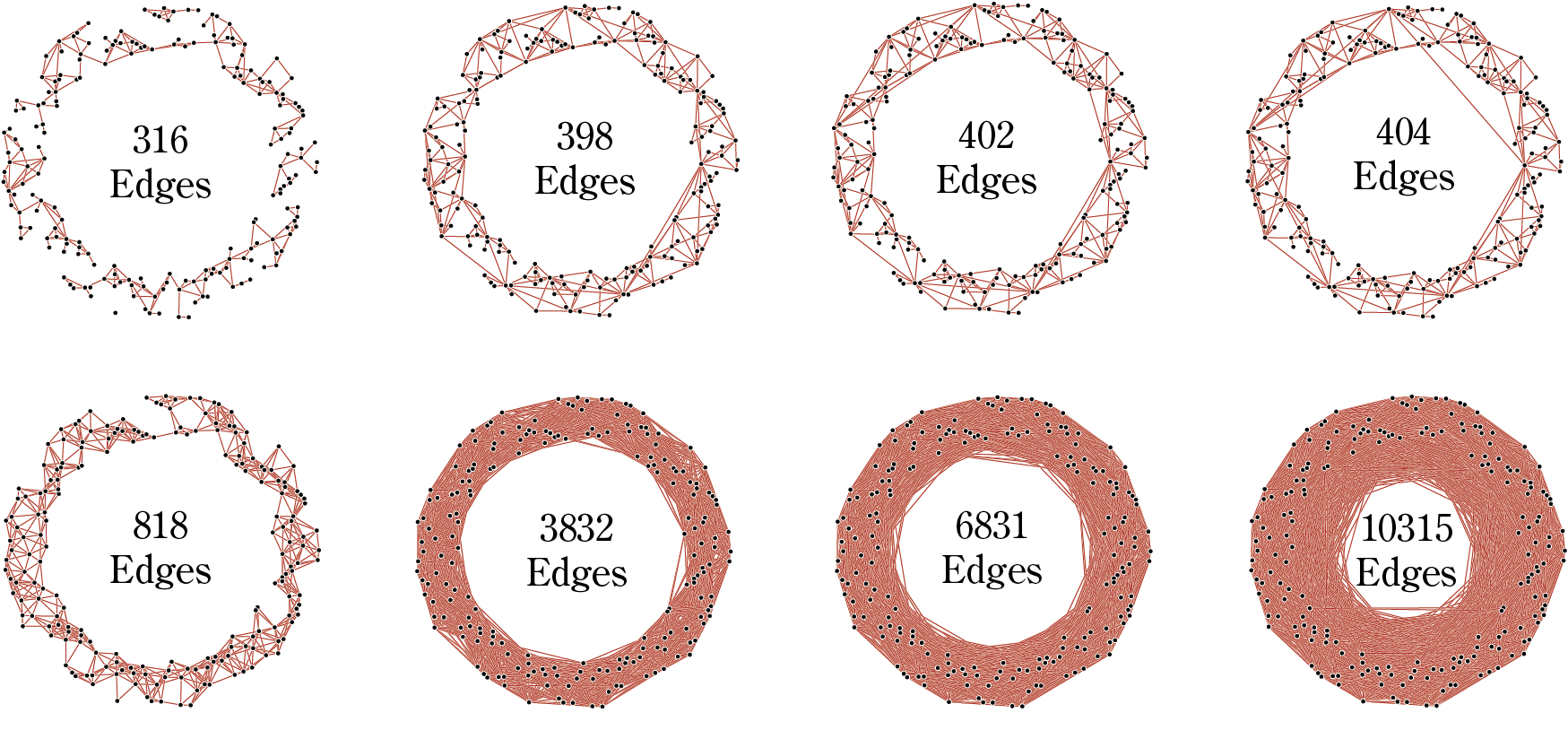}
    \caption{The top row shows the sparse graph filtration for scales ranging from 30 to 210.  The bottom row shows the corresponding Vietoris-Rips graph.}
\end{figure}

\paragraph*{Other Related Work}
There are a variety of methods to reduce the complexity of closely related complexes~\cite{blaser2019dowker,kerber2019barcodes,blaser2019practice,sheehy2021delaunay,blaser2018filtered,lesnick2024nerve,clemot2025delaunay}.
Zigzag persistence has also been applied to sparsifying Vietoris-Rips filtrations~\cite{oudot14zigzag}.
Several implementations of sparse Vietoris-Rips filtrations use the geometric foundations of Sheehy~\cite{ctralie2018ripser,bauer2021ripser,gudhi2026,dey2019simba}.
The implementation of Dey, Shi, and Wang~\cite{dey2019simba} combines the geometric and collapse techniques.
The Sparips algorithm of Brehm and Hardering~\cite{brehm2018sparips} is closest in spirit to the current paper.

Notably, Choudary, Kerber, and Raghvendra give the only approximation for Vietoris-Rips in general metric spaces with formal guarantees, having size $2^{O(d\log d)}$ and $\polylog(n)$-approximation.
McCabe~\cite{mccabe2026lower} proves lower bounds for the size of constant-factor approximations of Vietoris-Rips filtrations.
For constant $c \in [1,\sqrt{2})$, there exist finite metric spaces such that a $c$-approximate Vietoris-Rips filtration must have exponential size.
For any $c \ge 1$, there exist metric spaces such that a $c$-approximation of the Vietoris-Rips filtration is superlinear.
In this paper, we introduce the first constant-factor approximation for Vietoris-Rips filtrations with formal size guarantees.

The main constructions in this paper are motivated primarily by three prior works.
The first motivation is the work on simplicial map persistence by Dey, Fan, and Wang~\cite{dey2014computing}.
That paper used a more general persistence algorithm using simplicial maps to project the filtration onto a subsample.
The result is a weak interleaving over a discrete set of scales.
Our trace construction below is explicitly designed to model their approach in a way that gives a full interleaving.

The second motivation is the Sparips preprint by Brehm and Hardering\cite{brehm2018sparips}.
The metric contraction trees presented in that paper are a special case of our sparsifiers with extra metric assumptions.
However, the reader is cautioned that the main interleaving claims of that paper depend on the false assumption that inclusion up to homotopy equivalence suffices for interleaving of persistence modules.
Their main construction can be proven to give an interleaving, but the proof would require showing commutativity of the projections with the inclusions, as in our sparse projection lemma below.

The third motivation is the work by Alonso\cite{alonso2025multicover} on sparsifying multicover bifiltrations.
We modified their definition of covering maps in a way that allows the resulting projection to be functorial.
This simplifies the analysis substantially and makes it easier to assign weights to points in the sparsification enabling the direct extension to bifiltrations.

\section{Background}\label{sec:background}

\paragraph*{Simplicial Complexes.}
\label{sec:persistence}
A \emph{simplicial complex} $K = (V,S)$ has a set of vertices and simplices, where each simplex is a subset of $V$, and if $\sigma \in S$ and $\tau \subset \sigma$, then $\tau \in S$.
We consider graphs to be $1$-dimensional simplicial complexes.
A \emph{simplicial map} $f:K \to L$ maps each vertex in $v \in K$ to a vertex $f(v) \in L$, and each simplex $\sigma \in K$ to a simplex $f(\sigma) = \{f(v) \mid v \in \sigma\} \in L$.
We will use the shorthand $xy$ for an edge $\{x,y\}$.
As such, if $y = x$, then $xy$ indicates the singleton $\{x\}$, a vertex.

Let $\Simp$ denote the category of simplicial complexes with simplicial maps.
A \emph{filtration} is a functor $F: \R_{\ge 0} \to \Simp$ such that $F(\alpha) \subseteq F(\beta)$ whenever $\alpha \le \beta$.
We write $F_\alpha = F(\alpha)$.
Viewing $\R_{\ge 0}$ as a poset category, a filtration is a function whose maps are inclusions.

Taking the homology of a filtration over a field yields a \emph{persistence module}, a functor
$(\R_{\ge 0},\le)\to \Vect$.
A morphism between persistence modules is a natural transformation, so it is a linear map for each parameter that commutes with the linear maps induced by the inclusions in the filtrations.
We will assume for the sake of downstream computation that homology is considered with coefficients in a finite field.

\paragraph*{Approximation of Filtrations.}
Let $F,G: \R_{\ge 0} \to \Simp$ be two filtrations and let $c \ge 1$.
Let $M$ and $N$ be their corresponding persistence modules.
$M$ and $N$ are \emph{multiplicatively $c$-interleaved} if there exist natural transformations $f_\alpha: M_\alpha \to N_{c\alpha}$ and $g_\alpha: N_\alpha \to M_{c\alpha}$ whose compositions commute in homology with the inclusions $F_\alpha \hookrightarrow F_{c^2\alpha}$ and $G_\alpha \hookrightarrow G_{c^2\alpha}$, respectively.
In this case, we say that $G$ is a multiplicative $c$-approximation of $F$.
That is, $G$ is a \emph{multiplicative $c$-approximation} of $F$ if their corresponding persistence modules are multiplicatively $c$-interleaved.
To establish such an interleaving, it is sufficient to construct simplicial maps satisfying the commutative diagrams in Theorem~\ref{thm:interleaving} in homology with $s = t = c$.

More generally, an \emph{$(s,t)$-interleaving} allows for multiplicative shifts $s,t \ge 1$, where the corresponding maps are $f_\alpha: M_\alpha \to N_{s\alpha}$ and $g_\alpha: N_\alpha \to M_{t\alpha}$.
Then compositions must commute between scales $\alpha$ and $st\alpha$.
In this case one can establish such an interleaving by contructing simplicial maps satisfying the commutative diagrams in Theorem~\ref{thm:interleaving} in homology with $s,t \ge 1$.

As such, given an $(s,t)$-interleaving of $F$ and $G$, if we reparameterize the filtration as $G'_\alpha = G_{\sqrt{s/t}\alpha}$, we obtain a $(\sqrt{st},\sqrt{st})$-interleaving, which is simply a multiplicative $\sqrt{st}$-interleaving.
So $G$ is a \emph{$\sqrt{st}$-approximation} of $F$.

The theory of persistence module interleaving is deep and the reader is directed to standard references for more details~\cite{chazal16structure,bauer20persistence}. 

\paragraph*{Graph Filtrations and Clique Complexes.}
Let $G = (V,E)$ be a graph.
Let $S \subset V$.
The \emph{induced subgraph of $G$ on $S$} is the maximal subgraph of $G$ on the vertex set $S$.
It is denoted $G[S]$.
Let $\Graph$ denote the category of graphs with simplicial maps.
A \emph{graph filtration} $G$ is a function $G:\R_{\ge 0}\to \Graph$.
Treating $\R_{\ge 0}$ as a poset category, $G$ is a functor.
That is, $G_\alpha = G(\alpha)$ is a graph, and $G_\alpha\subseteq G_\beta$ whenever $\alpha \le \beta$.

Given a graph $G = (V,E)$, its \emph{clique complex} is the simplicial complex $\clique(G)$ with vertices $V$ whose simplices are the cliques of $G$.
Simplicial maps on graphs induce simplicial maps on their clique complexes.
Thus a graph filtration $G$ induces a \emph{clique filtration} $\clique(G):\R_{\ge 0} \to \Simp$.

Given a metric $(P,\dist)$ and a scale parameter $\alpha \ge 0$, the \emph{Vietoris-Rips filtration} $\VR(P)$ is the clique filtration $\clique(G)$ for the graph filtration $G$ defined as
\[
    G_\alpha = \{xy \mid \dist(x,y) \le \alpha\}.
\]

We define the \emph{clique homology} of a graph $G$ as the homology of $\clique(G)$.
Let $G$ and $H$ be graphs.
Two simplicial maps $f,g:G\to H$ are \emph{equivalent in clique homology} if they induce the same maps in the homology of their clique complexes.

\paragraph*{Acyclic Carriers.}
To establish interleavings, we will need to prove that the simplicial maps are equivalent in homology.
We will do this using acyclic carriers.
The following definition is from Munkres~\cite{munkres84elements}.

\begin{definition}
    Given a pair of simplicial complexes $K$ and $L$, an \emph{acyclic carrier} is a function $\Phi$ mapping each simplex $\sigma$ in $K$ to a subcomplex $\Phi(\sigma) \subseteq L$ satisfying the following properties.
    \begin{romanenumerate}
        \item $\Phi(\sigma)$ is nonempty and acyclic.
        \item If $s$ is a face of $\sigma$, then $\Phi(s)\subseteq \Phi(\sigma)$.
    \end{romanenumerate}
\end{definition}

An acyclic carrier $\Phi$ \emph{carries} a simplicial map $f:K\to L$ if for all $\sigma\in K$, we have $f(\sigma)\in \Phi(\sigma)$.
A consequence of the acyclic carrier theorem~\cite[Theorem 13.3]{munkres84elements} is that any two simplicial maps carried by the same acyclic carrier are equivalent in homology.
More generally, following Bj\"{o}rner~\cite{bjorner1995topological}, if $\Phi(\sigma)$ is contractible for all $\sigma$, then in all maps carried by $\Phi$ are homotopic as maps on the geometric realization.
In such cases, we call $\Phi$ a \emph{contractible carrier}.

\paragraph*{Bifiltrations.}
A \emph{bifiltration} is a function $F:\R_{\ge 0}^2 \to \Simp$ such that $F_{\alpha,\omega} \subseteq F_{\beta,\tau}$ whenever $\alpha \le \beta$ and $\omega \ge \tau$.
For any fixed threshold $\omega$, we denote the corresponding one-parameter filtration as $F_{-,\omega}$.
Given two bifiltrations $F$ and $G$, we say that $G$ is a \emph{strict multiplicative $c$-approximation} of $F$ if $G_{-,\omega}$ is a multiplicative $c$-approximation of $F_{-,\omega}$ for all fixed $\omega$.

\paragraph*{Metrics in General Position.}
An $n$-point metric is in \emph{general position} if all non-zero distances are unique.
A \emph{finite metric measure space} $(P, \dist, \mu)$, consists of a metric space $(P,\dist)$ and a discrete distribution $\mu$ on $P$.
A finite metric measure space $(P, \dist, \mu)$ is in general position if $(P,\dist)$ is.
\section{Sparsifying Clique Filtrations}\label{sec:sparsifier-framework}

\subsection{The Definition of a Sparsifier}

In this section we define sparsifiers for clique filtrations on graphs.
A sparsifier for a graph filtration $G$ is used to produce another graph filtration $\sparse{G}$ that can approximate the original in terms of persistent homology.
We identify two key properties of a sparsifier that we call the delay and the distortion.
The main result of this section is that if a sparsifier has delay $s$ and distortion $t$ then the clique filtrations of $G$ and $\sparse{G}$ are $(s,t)$-interleaved in homology.
In terms of Vietoris-Rips filtrations, such a sparsifier implies a $\sqrt{st}$-approximate filtration.

Let $P$ be a finite set and let $\dist:P\times P\to \R_{\ge 0}$ be any symmetric function such that $\dist(x,x)=0$ for all $x\in P$.
Let $\extR$ denote the extended real line $\R \cup \{-\infty,\infty\}$.

\begin{definition}\label{def:sparsifier}
    A \emph{sparsifier} $\pi$ for $P$ assigns a map $\pi_\alpha:P\to P$ for each $\alpha\ge 0$.
    The maps are defined in terms of a rooted tree with vertex set $P$ and a function $m:P\to \extR_{>0}$ mapping each point to a \emph{merge time}.
    The merge time of the root is $\infty$.
    If $y$ is the parent of $x$ then $m(x) \le m(y)$.
    Finite merge times are distinct.
    For each $\alpha\ge 0$, the \emph{projection map} $\pi_{\alpha}$ maps $x\in P$ to its least ancestor $y$ of $x$ in the tree such that $m(y)>\alpha$.
\end{definition}

The projection maps are all retractions (identity on the image) and $\pi_0$ is the identity on $P$.
Note that if $\alpha\le \beta$, then $\pi_\beta \circ \pi_\alpha = \pi_\beta$.
The function $m$ is called the merge time because at $m(x)$, we want to simulate $x$ merging with its parent.
Thus, we refer to points in the image of $\pi_\alpha$ as \emph{active} at scale $\alpha$.


We use the same notation for projecting a point or projecting a subset of points.
That is, for $\sigma\subseteq P$, we have $\pi_\alpha(\sigma) := \{\pi_\alpha(x) \mid x\in \sigma\}$.
This is particularly useful for extending the projections to simplicial maps.
In this paper, the same projection map can induce simplicial maps between a variety of different complexes.
To distinguish between different maps, rather than giving more elaborate names and subscripts, we will indicate these different simplicial maps by writing out the domain and codomain either in diagrams or inline.
So, for example, $\pi_\beta: G_\alpha\to G_\beta$ and $\pi_\beta: G_\gamma\to G_\beta$ are two different maps with the same mapping on vertices.


\subsection{Traces}
Let $\pi_{[0,\alpha]}(\sigma)$ denote the sequence of distinct images of $\pi_\gamma(\sigma)$ obtained by performing all merge events as $\gamma$ ranges from $0$ to $\alpha$.
This notation allows us to track a simplex as it is projected to different simplices over time.

\begin{definition}
    The \emph{trace} $\tau$ assigns a graph filtration to any graph on the set $P$.
    For a sparsifier $\pi$, it is defined for all $\alpha\ge 0$ as follows.
    \begin{itemize}
        \item {[Vertices]} If $x\in P$, $\tau_\alpha(x)$ is the path from $x$ to $\pi_\alpha(x)$ in the sparsifier tree.
        \item {[Edges]} If $x, y\in P$, then $\tau_\alpha(xy)$ is $\pi_{[0,\alpha]}(xy)$ (as a set).
        \item {[General Graphs]} If $H$ is a graph, then $\tau_\alpha(H):= \bigcup_{\sigma\in H}\tau_\alpha(\sigma)$.
    \end{itemize}
\end{definition}

\noindent
The trace has several useful properties that follow directly from the definition.
\begin{itemize}
    \item {[Idempotent]} For all $\alpha$ and all graphs $H$, we have $\tau_\alpha(\tau_\alpha(H)) = \tau_\alpha(H)$.
    \item {[Filtration]} $\tau_{-}(H)$ is a filtration, i.e., for $\alpha\le \beta$, we have $\tau_\alpha(H)\subseteq\tau_\beta(H)$.
    \item {[Monotone]} If $A\subseteq B$, then $\tau_\alpha(A)\subseteq \tau_\alpha(B)$.
\end{itemize}

The most important property of the trace is that, the clique complex of the trace of a clique is always contractible.
This allows it the trace to define an acyclic carrier for both inclusion maps as well as for the projection maps.

\begin{lemma}\label{lem:acyclic_carrier}
    Let $\pi$ be a sparsifier for $(P,\dist)$ and let $\tau$ be the resulting trace.
    For all $\alpha\ge 0$ and all cliques $K$ with vertex set in $P$, the trace $\tau_\alpha(K)$ is acyclic in clique homology.
    More generally, $\clique\circ \tau_\alpha$ is a contractible carrier for both the inclusion map and the projection map $\pi_\alpha$.
\end{lemma}
\begin{proof}
    First, it is clear from the definition of $\tau_\alpha$ that for every $\sigma\subseteq P$, we have $\sigma = \pi_0(\sigma)\in \tau_\alpha(\sigma)$, so it carries the inclusion.
    Similarly, the definition guarantees that $\pi_\alpha(\sigma)\in \tau_\alpha(\sigma)$ so it also carries the projection.

    It remains only to prove that for all $K\subseteq P$, the complex $\clique(\tau_\alpha(K))$ is contractible.
    For this step, we give an explicit collapsing sequence from $\tau_\alpha(K)$ to $\pi_\alpha(K)$.
    At each step, we take the vertex $x$ that minimizes $m(x)$ and project it onto its parent $y$, contracting the edge $xy$.
    For clique complexes, the resulting map corresponds to a deformation retraction onto its image, $\tau_\alpha(\pi_{m(x)}(K))$ as long as $x$ is dominated by $y$ in the sense that every vertex adjacent to $x$ is also adjacent to $y$ (see~\cite{boissonnat2020edge,alonso23filtration}).
    We verify this by induction on the number of edge contractions.
    In the base case, $m(x) >\alpha$ and $\pi_\alpha(K) = K$, which is a clique, and is, therefore, contractible.
    Otherwise, the edge $xy$ is part of $\tau_\alpha(x)$.
    For any edge $xz$, we have $\pi_{m(x)}(xz) = xy$ and therefore $xy\in \tau_\alpha(xy)$.
    It follows that $x$ is dominated by $y$ and the contraction of $xy$ in $\tau_\alpha(\sigma)$ is a deformation retraction onto $\tau_\alpha(\pi_{m(x)}(K))$, which is itself contractible by induction.
\end{proof}


\subsection{The Sparse Filtration}

Given $(P,\dist)$, the graph filtration $G$ has vertices $P$ and simplices
\[
    G_\alpha = \{xy \mid \dist(x,y)\le \alpha\}.
\]
As an intermediate step in defining the sparsifier, we define the restricted graph $RG$ as
\[
    RG_\alpha = \{xy\in G_\alpha \mid \dist(x,y) < \min(m(x), m(y))\}.
\]
Finally, we define the sparse graph filtration as the trace of the restricted graph as follows.
\[
    \sparse{G}_\alpha = \tau_\alpha(RG_\alpha)
\]

The formal definition has a straightforward algorithmic interpretation.
As $\alpha$ increases from $0$ to $\infty$, we add an edge between any pair of active points of distance $\alpha$; 
this is the restricted graph.
At the merge time of any point, we add an edge to its parent and we add edges from its parent to any active neighbors (if they are not already present); this completes the trace of the edges added so far.

\begin{definition}
    The \emph{delay} of $\pi$ is the minimum $s\ge 1$ such that for all $\alpha$, the map $\pi_{\alpha s}: G_\alpha \to \tilde G_{\alpha s}$ is simplicial.    
\end{definition}

\begin{definition}
    The \emph{distortion} of $\pi$ is the minimum $t\ge 1$ such that for all $\alpha$, we have $\tau_\alpha(G_\alpha) \subseteq G_{t\alpha}$.
    In particular, all edges of $\sparse{G}_\alpha$ have length at most $t\alpha$.
\end{definition}

\begin{definition}
    The \emph{covering} of $\pi$ is the minimum value $c$ such that for all $\alpha$ and for all $x \in P$, we have $\dist(x,\pi_\alpha(x))\le c\alpha$.
\end{definition}

In the metric setting, having a bound on the covering can give bounds on the distortion, and (sometimes) the delay.
See the following lemma.
The proof is in Appendix~\ref{sec:metric_lemmas}

\begin{restatable}{lemma}{coveragetodistortion}\label{lem:bounds_from_covering}
    If $\dist$ satisfies the triangle inequality and $\pi$ has covering $c$, then $\pi$ has distortion at most $1+2c$.
    If, moreover, $c< \frac{1}{2}$, then $\pi$ has delay at most $\frac{1}{1-2c}$.
\end{restatable}

The following lemma is the only place where any technical results from algebraic topology are required.
Even here, everything required may be found in the first chapter of Munkres~\cite{munkres84elements}.

\begin{lemma}[Sparse Projection Lemma]\label{lem:sparse-projection}
    If $\pi$ be a sparsifier with delay $s$ and distortion $t$, then for all $\alpha\le \beta$,
    \begin{romanenumerate}
        \item $\pi_\beta: \sparse{G}_\alpha \to \sparse{G}_\beta$ exists and commutes in clique homology with $\sparse{G}_\alpha \hookrightarrow \sparse{G}_\beta$, and
        \item $\pi_{s\alpha}: G_\alpha \to G_{st\alpha}$ exists and commutes in clique homology with $G_\alpha \hookrightarrow G_{st\alpha}$.
    \end{romanenumerate}
\end{lemma}

\begin{proof}
    For both statements, we will use the trace $\tau$ as the acyclic carrier.
    This was shown to be acyclic and carries both the inclusion and the projection in Lemma~\ref{lem:acyclic_carrier}.
    Therefore, it will suffice to show that the trace of the domain is contained in the codomain of these maps.
    That is, we must show $\tau_\beta(\sparse{G}_\alpha) \subseteq \sparse{G}_\beta$ and $\tau_{s\alpha}(G_\alpha)\subseteq G_{st\alpha}$.
    Both claims follow from the properties of the trace and the definition of distortion.
    \[
        \tau_\beta(\sparse{G}_\alpha)  \subseteq \tau_\beta(\sparse{G}_\beta)  = \tau_\beta(\tau_\beta(RG_\beta))  = \tau_\beta(RG_\beta) = \sparse{G}_\beta.
    \]
    \[
        \tau_{s\alpha}(G_\alpha) \subseteq \tau_{s\alpha}(G_{s\alpha}) \subseteq G_{st\alpha}.
    \]
    The trace contains the projection, so this will also guarantee that the maps exist.
\end{proof}

The Sparse Projection Lemma will be instrumental in proving the main approximation theorem of this section as follows.

\begin{theorem}\label{thm:interleaving}
    Let $P$ be a point set and let $\dist:P\times P$ be a non-negative function such that $\dist(x,x) = 0$ for all $x\in P$.
    Let $G$ be the graph filtration of $(P,\dist)$.
    Let $\pi$ be a sparsifier of $G$ with delay $s$ and distortion $t$.
    Then the corresponding sparse graph filtration $\sparse{G}$ is $(s,t)$-interleaved with $G$ (in clique homology).
\end{theorem}

\begin{proof}
    We need only show the following diagrams commute in clique homology for all $\alpha\le \beta$~\cite{chazal16structure}.
{\large
\[
\begin{array}{ll}
\begin{tikzcd}[boxedcd]
I.\phantom{II} & & G_{t\alpha} \arrow[r, hook] & G_{t\beta\phantom{s}} \\
& \sparse{G}_{\alpha} \arrow[r, hook] \arrow[ur, hook] & \sparse{G}_{\beta} \arrow[ur, hook] &
\end{tikzcd}
&
\begin{tikzcd}[boxedcd]
II. &G_{\alpha} \arrow[r, hook] \arrow[dr, "\pi_{s\alpha}"'] & G_{\beta} \arrow[dr, "\pi_{s\beta}"] \\
& & \sparse{G}_{s\alpha} \arrow[r, hook] & \sparse{G}_{s\beta\phantom{t}}
\end{tikzcd}
\vspace{1em}
\\
\begin{tikzcd}[boxedcd]
III. & G_{\alpha} \arrow[rr, hook] \arrow[dr, "\pi_{s\alpha}"'] & &  G_{st\alpha} \\
& & \sparse{G}_{s\alpha} \arrow[ur, hook] &
\end{tikzcd}
&
\begin{tikzcd}[boxedcd]
IV. & & G_{t\alpha} \arrow[dr, "\pi_{st\alpha}"] & \\
&\sparse{G}_{\alpha} \arrow[rr, hook] \arrow[ur, hook] & & \sparse{G}_{st\alpha}  
\end{tikzcd}
\end{array}
\]
}

Diagram I.\ commutes already so it also commutes in clique homology (i.e., by functoriality).
Recall that $\pi_{s\beta} = \pi_{s\beta}\circ \pi_{s\alpha}$, so Diagram II.\ commutes by item (i) of the Sparse Projection Lemma (Lemma~\ref{lem:sparse-projection}).
Diagrams III.\ and IV.\ are simply immediate consequences of the Sparse Projection Lemma.
\end{proof}

\subsection{An Application in Doubling Metrics}

The sparsifier framework of this section gives a linear-size sparse $(1+\e)$-approximation in doubling metrics.
One simply uses a net-tree variant called the greedy tree as the sparsifier tree and sets the merge times to be the distance to the parent.
We call this the greedy sparsifier and it is built using a parameter $\delta$ that controls the approximation.
This construction matches the prior results, though it does have the advantage that it is a clique filtration and does not require perturbation or nerve arguments.
We state the theorem here and defer the longer description to Section~\ref{sec:sparsification-doubling-metrics} in the appendix.

\begin{restatable}{theorem}{sparsedoubling}\label{thm:greedy_approx}
    Let $(P,\dist)$ be an $n$-point metric in general position with doubling dimension $\ddim$.
    Choose $\e\in \left(0,\frac{1}{2}\right)$ and let the $\delta$ parameter be such that $\e = \frac{4\delta}{1-4\delta}$.
    The greedy sparsifier with parameter $\delta$ gives a $(1+\e)$-approximation to the Vietoris-Rips filtration with only $\left(\frac{1}{\e}\right)^{O(\ddim)}n$ edges.
    The number of $p$-simplices is at most $\left(\frac{1}{\e}\right)^{O(p\ddim)}n$.
\end{restatable}

\section{A Vietoris-Rips Sparsifier for Any Metric Space}
\label{sec:sparsification-general-metrics}

In this section, we show how to construct a sparsifier for an arbitrary metric space in general position.
The key idea is to use a $k$-level random sampling method to build a sparsifier tree.
The main result is a family of sparse clique filtrations with a subquadratic number of edges (in expectation).
Specific choices of parameters give a $2\sqrt{3}$-approximation with $O(n^{4/3})$ edges or a $4\sqrt{5}$-approximation with only $O(n^{6/5})$ edges.
In the latter case, even the number of triangles is subquadratic.

\subsection{Defining the $k$-Level Sparsifier}

Fix an integer $k\ge 1$ and a probability $\rho$.
We will partition the input points into $k$ different levels.
All points start in level $0$, call this set $L_0$.
Each point of $L_0$ is moved to $L_1$ independently with probability $\rho$.
Then, each point in $L_1$ is promoted to $L_2$ independently with probability $\rho$.
This continues up to level $L_{k-1}$, the highest level.
We construct a level hierarchy by setting the parent of a point to be the nearest point in a higher level (not all points will get a parent).
The merge time of a point is its distance to its parent in the level hierarchy, breaking ties arbitrarily.
If there is no parent, the merge time is $\infty$.

The level hierarchy is not the sparsifier tree.
The \emph{$k$-level sparsifier tree} is defined by setting the parent of each point $x$ to be its minimum ancestor $y$ in the level hierarchy that has $m(y)> m(x)$.
To complete the tree, an arbitrary root is chosen among the points with infinite merge times and is set as the parent of these points.

\subsection{Bounding the Delay and the Distortion}

To prove the approximation guarantees for the $k$-level sparsifier, we will use Theorem~\ref{thm:interleaving}.
As such, we start by bounding the delay and the distortion.

\begin{figure}
    \centering
    \includegraphics[width=0.25\linewidth]{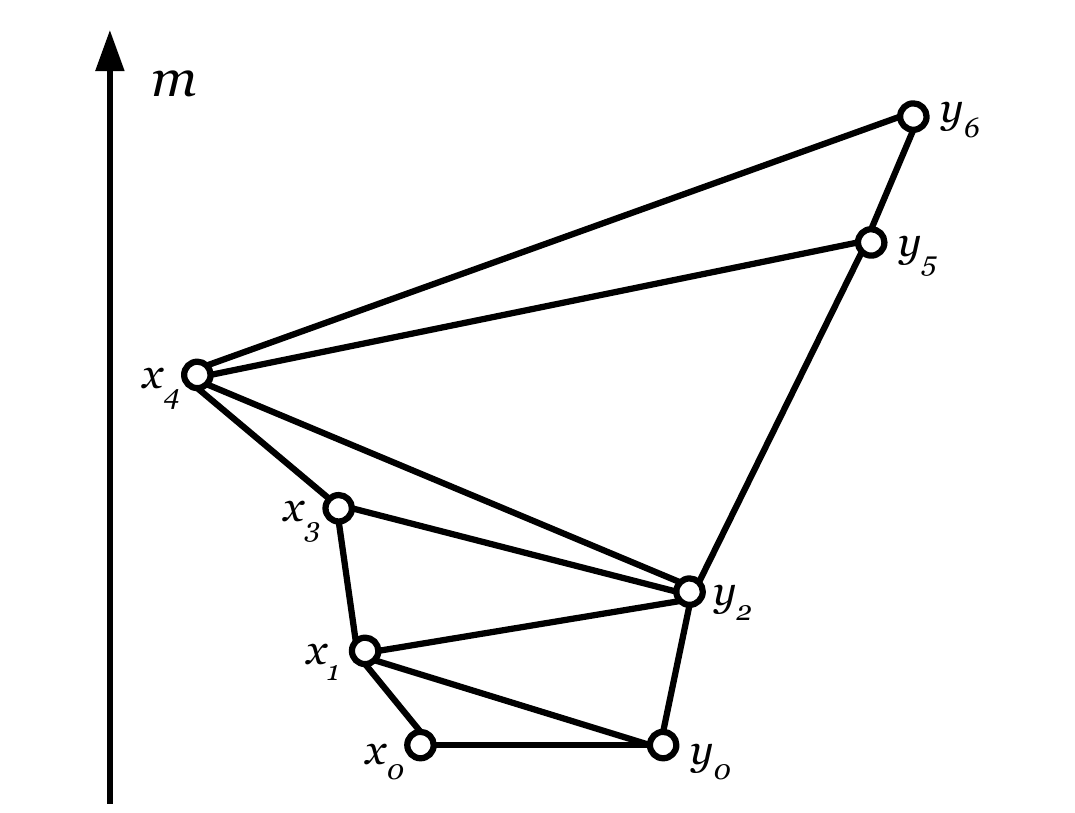}
    \caption{This figure shows the sequence of projections for an edge $x_0y_0$.
    Points are plotted with height representing merge time.}
    \label{fig:projection-ladder}
\end{figure}

\begin{lemma}\label{lem:klevel_delay}
    The $k$-level sparsifier $\pi$ has delay at most $4^{k-1}$.
\end{lemma}
\begin{proof}
    Let $s = 4^{k-1}$ and let $xy\in G_\alpha$.
    We will show the stronger fact that $\pi_{s\alpha}(xy) \in RG_{s\alpha}$.
    Let $(x_0y_0,x_1y_1,\ldots x_\ell y_\ell)$ denote the sequence of projections $\pi_{[0,\infty]}(xy)$ with $x_0y_0 = xy$.
    (See Figure~\ref{fig:projection-ladder}).
    At each step, set $\gamma_i = \dist(x_i,y_i)$.
    Without loss of generality, assume $m(x_i)< m(y_i)$.
    If $x_iy_i \in RG_{\gamma_i}$, then we stop.
    Otherwise, $m(x_i)\le\gamma_i$. So,
    \[
        \gamma_{i+1} = \dist(x_{i+1}, y_{i+1}) \le \dist(x_i, y_i) + \dist(x_i, x_{i+1}) \le \gamma_i + a_i m(x_i) \le (1+a_i)\gamma_i.
    \]
    where $a_i\ge 1$ is the number of levels in the level hierarchy between $x_i$ and its parent $x_{i+1}$.
    The total number of levels traversed for $x$ and $y$ in this sequence is at most $2(k-1)$.
    So, $\sum_i a_i \le 2k-2$.
    It follows that for every $j \le \ell$,
    \[
        \dist(x_j,y_j) = \gamma_j \le \gamma_0 \prod_{i=0}^{j-1}(1+a_i) \le \alpha 2^{\left(\sum_{i=0}^{j-1}a_i\right)} \le \alpha 4^{k-1} = s\alpha.
    \]
    Since every projection edge has length at most $4^{k-1}\alpha$, composition of projection maps guarantees that $\pi_{s\alpha}(xy) = \pi_{s\alpha}(x_\ell y_\ell)$.
    Note that $x_\ell y_\ell$ is either a single point, or $x_\ell y_\ell \in RG_{\gamma_\ell} \subseteq \sparse{G}_{s\alpha}$.
    So the delay is at most $s$.
\end{proof}

\begin{lemma}\label{lem:klevel_distortion}
    The $k$-level sparsifier $\pi$ has distortion at most $2k-1$.
\end{lemma}

\begin{proof}
    By Lemma~\ref{lem:bounds_from_covering}, it suffices to prove the covering is at most $k-1$.
    By the triangle inequality, the distance from $x$ to $\pi_\alpha(x)$ is at most the length of the path between these vertices in the level hierarchy.
    Because the merge times are defined as the lengths of these edges, this is a path of at most $k-1$ edges, all of which have length at most $\alpha$.
    Thus, the total distance is at most $(k-1)\alpha$.     
\end{proof}

\subsection{The Size of the $k$-level Sparse Filtration}

To count the edges, we first bound the number of edges in the restricted graph.
Recall from Section~\ref{sec:sparsifier-framework} this is the graph filtration of edges $xy\in G_\alpha$ such that $\dist(x,y) < \min(m(x),m(y))$.

\begin{lemma}\label{lem:klevel_complexity}
    For any $k$-level sparsifier with parameter $\rho$, the restricted graph has $O\left(\frac{n}{\rho} + \rho^{2k-2}n^2\right)$ edges in expectation.
\end{lemma}

\begin{proof}
    The merge time of each point is the distance to the first point of a higher level.
    As a result, every restricted edge has both ends in the same level.
    For any point $x$ in a level $L_i$ for some $i< k-1$, consider the ordering of $L_i$ by distance to $x$.
    The neighbors of $x$ will be contained in the prefix of this ordering until the first point in a higher level.
    As each point is promoted to the next level independently with probability $\rho$, the expected number of neighbors of $x$ is $\frac{1}{\rho}$.

    In level $L_{k-1}$, all vertices are connected eventually (merge times are infinite in $L_{k-1}$).
    Each point reaches $L_{k-1}$ with probability $\rho^{k-1}$.
    Thus each pair forms an edge in the top level with probability $\rho^{2k-2}$.
    By linearity of expectation, the expected number of such edges is $\binom{n}{2}\rho^{2k-2}$.
    In total, the expected number of edges is at most
    \[
        O\left(\frac{n}{\rho} + \rho^{2k-2}n^2\right)
        \qedhere
    \]
\end{proof}

\subsection{The Sparse Approximation Theorem for General Metrics}

\begin{theorem}\label{thm:klevel_approx}
    Let $(P,\dist)$ be an $n$-point metric space in general position.
    There exists a clique filtration that $2^{k-1}\sqrt{2k-1}$-approximates the Vietoris-Rips filtration on $P$.
    It has at $O\left(kn^{\frac{2k}{2k-1}}\right)$ edges and $O\left((kn^{\frac{2k}{2k-1}})^{\frac{p+1}{2}}\right)$ $p$-simplices.
\end{theorem}
\begin{proof}
    The desired filtration is formed using the $k$-level sparsifier and then reparameterizing to balance between the distortion and the delay.
    By Lemma~\ref{lem:klevel_delay} and~\ref{lem:klevel_distortion}, the delay $s$ is at most $4^{k-1}$ and the distortion $t$ is at most $2k-1$.
    Theorem~\ref{thm:interleaving} then implies that the $k$-level sparsification of the Vietoris-Rips filtration will be $(4^{k-1}, 2k-1)$-interleaved with the full Vietoris-Rips filtration.
    So, reparameterizing this filtration as $\sparse{G} \circ \sqrt{\frac{s}{t}}$ is a $\sqrt{st}$-approximation, where
    \[
        \sqrt{st} = 2^{k-1}\sqrt{2k-1}.
    \]

    Using Lemma~\ref{lem:klevel_complexity}, the number of edges in the restricted graph is minimized (asymptotically) by choosing $\rho = n^{\frac{-1}{2k-1}}$.
    By this choice, the number of edges in $RG$ is $O\left(n^{\frac{2k}{2k-1}}\right)$.

    Then, observe that because the tree height is bounded, each edge in the restricted graph will be projected to at most $2k-1$ edges in the sparse graph.
    The sparse graph also has an edge from each point to its parent.
    So, in total, the expected number of edges is $O(kn^{\frac{2k}{2k-1}})$.
    This is the expected number of edges, so, for some $k$-level sparsifier, this bound is realized.

    The $p$-simplices are $(p+1)$-cliques in the graph.
    As shown by Kruskal~\cite{kruskal1963number}, the number of such cliques for a fixed number of edges is maximized when the edges themselves form a clique.
    It follows that the number of $(p+1)$-cliques in a graph with $e$ edges is at most $O(e^{\frac{p+1}{2}})$.
    So, in the sparse filtration, the number of $p$-simplices is at most $O\left((kn^{\frac{2k}{2k-1}})^{\frac{p+1}{2}}\right)$.
\end{proof}
\section{Sparsifying Degree-Rips Filtrations}\label{sec:sparse-degree-rips}

Vietoris-Rips filtrations can be modified to reflect not only the distance, but also a measure on a metric space.
For this section, the input is a \emph{finite metric measure space} $(P, \dist, \mu)$ in general position, where $(P,\dist)$ is a metric in general position and $\mu$ is a discrete distribution on $P$.
The idea is to have two parameters, one that indicates the scale and the other to indicate a threshold on the local density (see Blumberg and Lesnick \cite{blumberg2024stability} as well as Rolle and Scoccola~\cite{rolle2024stable}).
One such approach is the Degree-Rips filtration, a $2$-parameter filtration (a \emph{bifiltration}) on a metric space $(P,\dist)$ that weights points according to their degree, i.e., the number of neighbors at a given scale or more generally by the mass of a metric ball around the point.

In this section, we will prove that the same sparsifier for the Vietoris-Rips filtration will also sparsify the degree-Rips filtration.
Interestingly, there is no need to consider the specific measure when building the sparsifier.
In other words, it suffices to approximate the distances and the approximation of the bifiltration holds for any measure.

A \emph{neighbor system} $\nbrs_\pdot$ on a set $P$ associates a filtration to each point $x$ in $P$.
That is, for $\alpha\le \beta$, we have 
\[
    \nbrs_\alpha(x)\subseteq \nbrs_\beta(x).
\]
The standard metric neighbor system is defined with metric balls, i.e.,
\[
    \nbrs_\alpha(x) := \{y\in P \mid \dist(x,y)\le \alpha\}.
\]
Given a neighbor system and a measure $\mu$ on $P$, we define the \emph{measure bifiltration}
\[
    P_{\alpha,\omega} := \left\{x\in P\mid \mu\left(\nbrs_\alpha(x)\right)\ge \omega\right\}.
\]

Our definition is only slightly more general than the original formulation~\cite{blumberg2024stability} which only applied to the metric neighbor system.

A measure bifiltration on $P$ turns the graph filtration $G$ into a bifiltration defined as the following induced subgraph.
\[
    G_{\alpha,\omega} := G_\alpha[P_{\alpha,\omega}].
\]
Here, we overload notation slightly, using $G$ with one parameter to be the original filtration and $G$ with two parameter to indicate the bifiltration given by the measure bifiltration.
It happens that for the metric neighbor system, setting $\omega=0$ recovers the original filtration because $P_{\alpha,0} = P$ for all $\alpha$, so $G_{\alpha, 0} = G_\alpha$.

Given a finite metric measure space $(P, \dist, \mu)$, the clique filtration of $\{G_{\alpha,\omega}\}$ on the metric neighbor system $\nbrs$ is known as the \emph{degree-Rips filtration}.
Sometimes, this term is reserved only for the uniform measure on the points, because in that case, $\mu(\nbrs_\alpha(x))$ is exactly the degree of the point in $G_\alpha$ (plus one depending on whether points are adjacent to themselves).

To reason about these complexes, it is useful to identify what kinds of maps preserve the neighbor system.
We define these neighbor-preserving maps below and then prove that such maps extend to degree bifiltrations for any measure.

\begin{definition}\label{def:neighbor-preserving}
    Let $A$ and $B$ be filtrations with neighbor systems $\nbrs_\pdot^A$ and $\nbrs_\pdot^B$.
    A simplicial map $f:A_\alpha\to B_\beta$ is \emph{neighbor-preserving} if for all $x\in A_\alpha$, we have $\nbrs^A_\alpha(x)\subseteq \nbrs^B_\beta(f(x))$.
\end{definition}

The importance of this definition is encapsulated in the following lemma, which shows how neighbor-preserving maps extend to bifiltrations.

\begin{lemma}\label{lem:nbr-extension}
    Let $A$ and $B$ be simplicial filtrations with neighbor systems $\nbrs_\pdot^A$ and $\nbrs_\pdot^B$ over a set $P$.    
    Let $\mu$ be a measure on $P$, and let $f:A_\alpha\to B_\beta$ be a neighbor-preserving simplicial map.
    For all $\omega\ge 0$, the following restriction of $f$ is simplicial.
    \[
        f_\omega:A_{\alpha,\omega}\to B_{\beta,\omega}
    \]
\end{lemma}

\begin{proof}
    Because $f$ is simplicial, it suffices to show that the restriction $f_\omega$ maps vertices in $A_{\alpha,\omega}$ to vertices in $B_{\beta,\omega}$.
    Let $x$ be any vertex of $A_{\alpha,\omega}$, so $\mu\left(\nbrs^A_\alpha(x)\right) \ge \omega$.
    Because $f$ is neighbor-preserving, we have $\nbrs^A_\alpha(x)\subseteq \nbrs^B_\beta(f(x))$.
    The monotonicity of $\mu$ implies that
    \[
        \mu\left(\nbrs^B_\beta(f(x))\right) \ge \mu\left(\nbrs^A_\alpha(x)\right) \ge \omega.
    \]
    So, we conclude that for all $x\in A_{\alpha,\omega}$, we have $f_\omega(x) = f(x) \in B_{\beta,\omega}$ as desired.
\end{proof}

Given a sparsifier $\pi$, we define $\sparse{G}$ to be the resulting sparse filtration.
We use $\sparse{G}$ and $\pi$ to define a neighbor system $\sparse{\nbrs}$.
The sparse neighborhood of a point $x$ at scale $\alpha$ includes not only the adjacent vertices in $\sparse{G}_\alpha$, but also points that have previously projected to these vertices:
\[
    \sparse{\nbrs}_\alpha(x) := \left\{y\in P \mid \{x,\pi_\gamma(y)\} \in \sparse{G}_\alpha \text{ for some }\gamma\le \alpha\right\}.
\]

In other words, the sparse neighbor system is the union of the subtrees of the adjacent vertices.
This is then used to give the corresponding measure bifiltration:
\[
    \sparse{P}_{\alpha, \omega} := \left\{x\in P \mid \mu\left(\sparse{\nbrs}_\alpha(x)\right)\ge \omega\right\}
\]

\noindent
The \emph{sparse degree-Rips filtration} is defined as follows.
\[
    \sparse{G}_{\alpha,\omega} := \sparse{G}_\alpha[\sparse{P}_{\alpha, \omega}].
\]
It is just the induced subgraph on the vertices with sufficient mass.
The rest of this section is devoted to proving the following approximation theorem.
It says that for any $\mu$ and any fixed threshold $\omega$, the $\mu$-degree-Rips filtration and its sparsification are $(s,t + c)$ interleaved, where $s$, $t$, and $c$ are the delay, distortion, and covering of the sparsifier.


\[
\begin{tikzcd}[boxedcd]
    G_{\alpha,\omega} \arrow[rr, hook] \arrow[dr, "\pi_{s\alpha}"'] \arrow[dd,hook] & & G_{\beta,\omega} \arrow[dd,hook] \arrow[dr, "\pi_{s\beta}"] & \\
    & \sparse{G}_{s\alpha,\omega} \arrow[rr,hook] \arrow[dd,hook] & & \sparse{G}_{s\beta,\omega} \arrow[dd, hook]\\
    G_{\alpha,\tau} \arrow[rr, hook] \arrow[dr, "\pi_{s\alpha}"']  & & G_{\beta,\tau}  \arrow[dr, "\pi_{s\beta}"] & \\
    & \sparse{G}_{s\alpha,\tau} \arrow[rr,hook]  & & \sparse{G}_{s\beta,\tau}
\end{tikzcd}
\qquad
\begin{tikzcd}[boxedcd]
    & G_{t\alpha,\omega} \arrow[rr, hook] \arrow[dd, hook] & & G_{t\beta,\omega} \arrow[dd,hook] \\
    \sparse{G}_{\alpha,\omega} \arrow[ur,hook]\arrow[rr,hook] \arrow[dd,hook] & & \sparse{G}_{\beta,\omega} \arrow[dd, hook] \arrow[ur,hook]\\
    & G_{t\alpha,\tau} \arrow[rr, hook] & & G_{t\beta,\tau} \\
    \sparse{G}_{\alpha,\tau} \arrow[rr,hook] \arrow[ur,hook] & & \sparse{G}_{\beta,\tau} \arrow[ur,hook]
\end{tikzcd}
\]

\begin{theorem}
    Let $(P, \dist, \mu)$ be a finite metric measure space.
    Let $\pi$ be a sparsifier on $P$ with delay $s$, distortion $t$, and covering $c$.
    Let $G$ and $\sparse{G}$ denote the degree-Rips graph bifiltration and its sparsification respectively.
    Then, for all $\omega\ge 0$, the filtrations $G_{-,\omega}$ and $\sparse{G}_{-,\omega}$ are $(s,t+c)$-interleaved in clique homology.

    In particular, $\clique(\sparse{G})$ is a strict $\sqrt{s(t+c)}$-approximation of the degree-Rips filtration.
\end{theorem}

The proof of this theorem follows exactly the proof of Theorem~\ref{thm:interleaving}, even using the same maps on points.
The only difference is that in order to guarantee all the maps are neighbor-preserving, we use the covering and triangle inequality (see Lemma~\ref{lem:neighbor-preserving_maps}).
Then, the Metric Sparse Projection Lemma (Lemma~\ref{lem:metric-sparse-projection}) gives the commutativity of the inclusions and the projections in clique homology.

\begin{corollary}
    Let $(P,\dist,\mu)$ be an $n$-point metric measure space in general position with doubling dimension $\ddim$.
    Choose $\e\in \left(0,\frac{1}{2}\right)$ and let the $\delta$ parameter be such that $\e = \frac{5\delta}{1-4\delta}$.
    The greedy sparsifier gives a strict $(1+\e)$-approximation of the degree-Rips filtration.
\end{corollary}

\begin{corollary}
    Let $(P,\dist,\mu)$ be an $n$-point metric measure space in general position.
    There exists a clique bifiltration that $2^{k-1}\sqrt{3k-2}$-approximates the degree-Rips filtration on $P$.
\end{corollary}

{\large
\[
\begin{array}{ll}
\begin{tikzcd}[boxedcd]
I.\phantom{II} & & G_{(t+c)\alpha} \arrow[r, hook] & G_{(t+c)\beta\phantom{s}} \\
& \sparse{G}_{\alpha} \arrow[r, hook] \arrow[ur, hook] & \sparse{G}_{\beta} \arrow[ur, hook] &
\end{tikzcd}
&
\begin{tikzcd}[boxedcd]
II. &G_{\alpha} \arrow[r, hook] \arrow[dr, "\pi_{s\alpha}"'] & G_{\beta} \arrow[dr, "\pi_{s\beta}"] \\
& & \sparse{G}_{s\alpha} \arrow[r, hook] & \sparse{G}_{s\beta\phantom{(t+c)}}
\end{tikzcd}
\vspace{1em}
\\
\begin{tikzcd}[boxedcd]
III. & G_{\alpha} \arrow[rr, hook] \arrow[dr, "\pi_{s\alpha}"'] & &  G_{s(t+c)\alpha} \\
& & \sparse{G}_{s\alpha} \arrow[ur, hook] &
\end{tikzcd}
&
\begin{tikzcd}[boxedcd]
IV. & & G_{(t+c)\alpha} \arrow[dr, "\pi_{s(t+c)\alpha}"] & \\
&\sparse{G}_{\alpha} \arrow[rr, hook] \arrow[ur, hook] & & \sparse{G}_{s(t+c)\alpha}  
\end{tikzcd}
\end{array}
\]
}


\begin{lemma}\label{lem:neighbor-preserving_maps}
    Let $(P,\dist)$ be a metric space and let $\pi$ be a sparsifier with delay $s$, distortion $t$, and covering $c$.
    For all $x\in P$, we have the following.
    \begin{romanenumerate}
        \item If $\beta \ge s\alpha$, then $\pi_\beta: G_\alpha\to \sparse{G}_\beta$ is neighbor-preserving.
        \item If $\beta \ge (t+c)\alpha$, then $\sparse{G}_\alpha\hookrightarrow G_\beta$ is neighbor-preserving.
        \item If $\alpha\le \beta$ and $\gamma\le \beta$, then $\pi_\gamma:\sparse{G}_\alpha\to \sparse{G}_\beta$ is neighbor-preserving.
        \item If $\beta \ge \max\{t\alpha, t\gamma, \alpha + c\gamma\}$, then $\pi_\gamma:G_\alpha \to G_\beta$ is neighbor-preserving. 
    \end{romanenumerate}
\end{lemma}

\begin{proof}
    \noindent
    \textit{(i):} Fix any $y$ in $\nbrs_\alpha(x)$.
    That is, $xy \in G_\alpha$.
    By the definition of delay, we know that $\pi_\beta(xy)\in \sparse{G}_\beta$.
    Equivalently, $\{\pi_\beta(x),\pi_\beta(y)\}\in \sparse{G}_\beta$, and so, $y\in \sparse{\nbrs}_\beta(\pi_\beta(x))$.

    \noindent
    \textit{(ii):} Fix any $y$ in $\sparse{\nbrs}_\alpha(x)$.
    That is, $\{x,\pi_\gamma(y)\} \in \sparse{G}_\alpha$ for some $\gamma\le \alpha$.
    The distortion bound implies that $\dist(x, \pi_\gamma(y))\le t\alpha$.
    So, by the triangle inequality,
    \[
        \dist(x, y)
            \le \dist(x, \pi_\gamma(y)) + \dist(\pi_\gamma(y), y)
            \le t\alpha + c\gamma
            \le (t+c)\alpha
            \le \beta.
    \]
    It follows that $y\in \nbrs_\beta(x)$.

    \noindent
    \textit{(iii):} 
    Fix any $y$ in $\sparse{\nbrs}_\alpha(x)$.
    So, for some $\eta\le \alpha$, we have $\{x,\pi_\eta(y)\}\in \sparse{G}_\alpha$.
    It follows that $\{\pi_\gamma(x),\pi_\gamma(\pi_\eta(y))\} \in \sparse{G}_{\max(\alpha,\gamma)}$.
    By the definition of the sparsifier, we have $\pi_\gamma(\pi_\eta(y)) = \pi_{\max(\gamma,\eta)}(y)$.
    Given that $\gamma,\eta \le \beta$, we have $\{\pi_\gamma(x),\pi_{\max(\gamma,\eta)}(y)\} \in \sparse{G}_\beta$.
    Thus, $y\in \sparse{\nbrs}_\beta(\pi_\gamma(x))$ as desired.

    \noindent
    \textit{(iv):} 
    First, the condition that $\beta \ge \max\{t\alpha, t\gamma\}$ and the definition of distortion suffice to guarantee that the map exists and is simplicial.
    Fix any $y$ in $\nbrs_\alpha(x)$.
    So, $\dist(x,y)\le \alpha$.
    By the triangle inequality and the covering $c$, we have
    \[
        \dist(y,\pi_\gamma(x)) \le \dist(x,y) + \dist(x,\pi_\gamma(x)) \le \alpha + c\gamma \le \beta.
    \]
    Thus, $y\in \nbrs_\beta(\pi_\gamma(x))$ as desired.

\end{proof}

\begin{lemma}[Metric Sparse Projection Lemma]\label{lem:metric-sparse-projection}
    Let $(P,\dist, \mu)$ be a finite metric measure space in general position.
    Let $\pi$ be a sparsifier with delay $s$, distortion $t$, and covering $c$.
    For all $\alpha\le \beta$ and all $\omega\ge 0$,
    \begin{romanenumerate}
        \item $\pi_\beta: \sparse{G}_{\alpha,\omega} \to \sparse{G}_{\beta,\omega}$ commutes in clique homology with the inclusion $\sparse{G}_{\alpha,\omega} \hookrightarrow \sparse{G}_{\beta,\omega}$.
        \item $\pi_{s\alpha}: G_{\alpha,\omega} \to G_{s(t+c)\alpha,\omega}$ commutes in clique homology with the inclusion $G_{\alpha,\omega} \hookrightarrow G_{s(t+c)\alpha,\omega}$.
    \end{romanenumerate}
\end{lemma}

\begin{proof}
    \textit{(i)}: 
    We first observe that for every point $x$ in $\sparse{P}_{\alpha,\omega}$ and all $\gamma\le \beta$, we have $\pi_\gamma(x)\in \sparse{P}_{\beta,\omega}$.
    This follows from Lemma~\ref{lem:neighbor-preserving_maps}(iii).
    It follows that the points of $\tau_\beta(x)$ are all in $\sparse{P}_{\beta,\omega}$.
    For any simplex $\sigma$ in $\sparse{G}_{\alpha,\omega}$, we know from Lemma~\ref{lem:acyclic_carrier} that $\tau_\beta(\sigma)\subseteq \sparse{G}_\beta$.
    As we have shown the points of $\tau_\beta(\sigma)$ are all in $\sparse{P}_{\beta,\omega}$, it follows that $\tau_\beta(\sigma)\subseteq \sparse{G}_\beta[\sparse{P}_{\beta,\omega}] = \sparse{G}_{\beta,\omega}$.
    So, $\tau_\beta$ defines a contractible carrier even when the codomain is restricted to $\sparse{G}_{\beta,\omega}$.
    The result now follows from the acyclic carrier theorem as in Lemma~\ref{lem:sparse-projection}.
    
    \textit{(ii)}: As in part \textit{(i)}, it suffices to show that for any $\sigma\in G_{\alpha,\omega}$, the trace $\tau_{s\alpha}(\sigma)$ is contained in $G_{s(t+c)\alpha,\omega}$.
    Again, the trace defines a contractible carrier by Lemma~\ref{lem:acyclic_carrier}, so it will also give the desired equivalence in homology for the restriction.
    Let $x \in P_{\alpha,\omega}$ be any point.
    We need only show that for all $\gamma\le s\alpha$, we have $\pi_{\gamma}(x)\in P_{s(t+c)\alpha, \omega}$.
    The map $\pi_\gamma: G_\alpha \to G_{s(t+c)\alpha}$ is neighbor-preserving by Lemma~\ref{lem:neighbor-preserving_maps}(iv).
    One simply verifies that $\beta = s(t+c)\alpha \ge \max\{t\alpha, t\gamma, \alpha + c\gamma\}$.
    This implies that $\nbrs_\alpha(x)\subseteq \nbrs_{s(t+c)\alpha}(\pi_\gamma(x))$ and therefore,
    \[
        \mu(\nbrs_{s(t+c)\alpha}(\pi_\gamma(x))) \ge \mu(\nbrs_\alpha(x)) \ge \omega.
    \]
    It follows that $\pi_\gamma(x)\in P_{s(t+c)\alpha,\omega}$ as desired.
\end{proof}

\bibliographystyle{plain}
\bibliography{references}

@inproceedings{boissonnat2020edge,
	address = {Dagstuhl, Germany},
	author = {Jean-Daniel Boissonnat and Siddharth Pritam},
	booktitle = {36th International Symposium on Computational Geometry (SoCG 2020)},
	doi = {10.4230/LIPIcs.SoCG.2020.19},
	editor = {Sergio Cabello and Danny Z. Chen},
	isbn = {978-3-95977-143-6},
	issn = {1868-8969},
	pages = {19:1--19:15},
	publisher = {Schloss Dagstuhl -- Leibniz-Zentrum f{\"u}r Informatik},
	series = {Leibniz International Proceedings in Informatics (LIPIcs)},
	title = {{Edge Collapse and Persistence of Flag Complexes}},
	url = {https://drops.dagstuhl.de/entities/document/10.4230/LIPIcs.SoCG.2020.19},
	urn = {urn:nbn:de:0030-drops-121777},
	volume = {164},
	year = {2020}}

@inproceedings{alonso23filtration,
	author = {{\'A}ngel Javier Alonso and Michael Kerber and Siddharth Pritam},
	booktitle = {Proceedings of the Symposium on Algorithm Engineering and Experiments (ALENEX)},
	doi = {10.1137/1.9781611977561.ch3},
	eprint = {https://epubs.siam.org/doi/pdf/10.1137/1.9781611977561.ch3},
	pages = {27--38},
	title = {Filtration-Domination in Bifiltered Graphs},
	url = {https://epubs.siam.org/doi/abs/10.1137/1.9781611977561.ch3},
	year = {2023}}

@incollection{bjorner1995topological,
	author = {Anders Bj{\"o}rner},
	booktitle = {Handbook of Combinatorics},
	chapter = {34},
	editor = {R. Graham M. Gr{\"o}tschel and L. Lov{\'a}sz},
	pages = {1819--1872},
	publisher = {Elsevier, Amsterdam},
	title = {Topological Methods},
	volume = {2},
	year = {1995}}

@misc{brehm2018sparips,
	archiveprefix = {arXiv},
	author = {Bernhard Brehm and Hanne Hardering},
	eprint = {1807.09982},
	note = {arXiv:1807.09982},
	primaryclass = {cs.CG},
	title = {Sparips},
	url = {https://arxiv.org/abs/1807.09982},
	year = {2018}}

@inproceedings{ester1996density,
	author = {Martin Ester and Hans-Peter Kriegel and J{\"o}rg Sander and Xiaowei Xu},
	booktitle = {Proceedings of the Second International Conference on Knowledge Discovery and Data Mining (KDD-96).},
	number = {34},
	pages = {226--231},
	title = {A density-based algorithm for discovering clusters in large spatial databases with noise},
	year = {1996}}

@article{blaser2019dowker,
	author = {Blaser, Nello and Brun, Morten},
	doi = {10.1007/s41468-019-00028-9},
	journal = {Journal of Applied and Computational Topology},
	number = {1},
	pages = {1--28},
	title = {Sparse Dowker Nerves},
	url = {https://arxiv.org/pdf/1802.03655},
	volume = {3},
	year = {2019}}

@article{blumberg2024stability,
	author = {Blumberg, Andrew J. and Lesnick, Michael},
	doi = {10.1007/s10208-022-09576-6},
	journal = {Foundations of Computational Mathematics},
	number = {2},
	pages = {385--427},
	title = {Stability of 2-Parameter Persistent Homology},
	url = {https://arxiv.org/pdf/2010.09628},
	volume = {24},
	year = {2024}}

@article{buchet2016measures,
	author = {Buchet, Micka{\"e}l and Chazal, Fr{\'e}d{\'e}ric and Oudot, Steve Y. and Sheehy, Donald R.},
	doi = {10.1016/j.comgeo.2016.07.001},
	journal = {Computational Geometry: Theory and Applications},
	pages = {70--96},
	title = {Efficient and Robust Persistent Homology for Measures},
	url = {https://arxiv.org/pdf/1306.0039},
	volume = {58},
	year = {2016}}

@article{chazal2021tda,
	author = {Chazal, Fr{\'e}d{\'e}ric and Michel, Bertrand},
	journal = {Frontiers in Artificial Intelligence},
	pages = {667963},
	title = {An Introduction to Topological Data Analysis: Fundamental and Practical Aspects for Data Scientists},
	url = {https://arxiv.org/pdf/2004.04955},
	volume = {4},
	year = {2021}}

@article{choudhary2019permutahedron,
	author = {Choudhary, Aruni and Kerber, Michael and Raghvendra, Sharath},
	doi = {10.1007/s00454-017-9951-2},
	journal = {Discrete {\&} Computational Geometry},
	number = {1},
	pages = {42--80},
	title = {Polynomial-Sized Topological Approximations Using the Permutahedron},
	url = {https://pure.mpg.de/rest/items/item_3024390_2/component/file_3024391/content},
	volume = {61},
	year = {2019}}

@article{choudhary2021rips,
	author = {Choudhary, Aruni and Kerber, Michael and Raghvendra, Sharath},
	doi = {10.1007/s41468-021-00072-4},
	journal = {Journal of Applied and Computational Topology},
	number = {3},
	pages = {425--458},
	title = {Improved Approximate {Rips} Filtrations with Shifted Integer Lattices and Cubical Complexes},
	url = {https://arxiv.org/pdf/2105.05151},
	volume = {5},
	year = {2021}}

@article{dey2019simba,
	author = {Dey, Tamal K. and Shi, Dayu and Wang, Yusu},
	doi = {10.1145/3284360},
	journal = {{ACM} Journal of Experimental Algorithmics},
	number = {1},
	title = {{SimBa}: An Efficient Tool for Approximating {Rips}-Filtration Persistence via Simplicial Batch Collapse},
	url = {https://arxiv.org/pdf/1609.07517},
	volume = {24},
	year = {2019}}

@article{ghrist2008barcodes,
	author = {Ghrist, Robert},
	journal = {Bulletin of the American Mathematical Society},
	number = {1},
	pages = {61--75},
	title = {Barcodes: The Persistent Topology of Data},
	url = {https://www.ams.org/journals/bull/2008-45-01/S0273-0979-07-01191-3/S0273-0979-07-01191-3.pdf},
	volume = {45},
	year = {2008}}

@article{kerber2019barcodes,
	author = {Kerber, Michael and Schreiber, Hannah},
	doi = {10.1007/s00454-018-0030-0},
	journal = {Discrete {\&} Computational Geometry},
	number = {4},
	pages = {852--879},
	title = {Barcodes of Towers and a Streaming Algorithm for Persistent Homology},
	url = {https://arxiv.org/pdf/1701.02208},
	volume = {61},
	year = {2019}}

@article{rolle2024stable,
	author = {Rolle, Alexander and Scoccola, Luis},
	journal = {Journal of Machine Learning Research},
	number = {258},
	pages = {1--74},
	title = {Stable and Consistent Density-Based Clustering via Multiparameter Persistence},
	url = {https://www.jmlr.org/papers/v25/21-1185.html},
	volume = {25},
	year = {2024}}

@article{sheehy2013linear,
	author = {Sheehy, Donald R.},
	doi = {10.1007/s00454-013-9513-1},
	journal = {Discrete {\&} Computational Geometry},
	number = {4},
	pages = {778--796},
	title = {Linear-Size Approximations to the {Vietoris}--{Rips} Filtration},
	url = {https://donsheehy.net/research/sheehy13linear.pdf},
	volume = {49},
	year = {2013}}

@inproceedings{alonso2025multicover,
	author = {Alonso, {\'A}ngel Javier},
	booktitle = {Proceedings of the 41st International Symposium on Computational Geometry ({SoCG} 2025)},
	doi = {10.4230/LIPIcs.SoCG.2025.6},
	pages = {6:1--6:18},
	series = {Leibniz International Proceedings in Informatics ({LIPIcs})},
	title = {A Sparse Multicover Bifiltration of Linear Size},
	url = {https://arxiv.org/pdf/2411.06986},
	volume = {332},
	year = {2025}}

@inproceedings{blaser2019practice,
	author = {Blaser, Nello and Brun, Morten},
	booktitle = {Machine Learning and Knowledge Extraction ({CD-MAKE} 2019)},
	doi = {10.1007/978-3-030-29726-8_17},
	pages = {272--284},
	series = {Lecture Notes in Computer Science},
	title = {Sparse Nerves in Practice},
	url = {https://arxiv.org/pdf/1904.10550},
	volume = {11713},
	year = {2019}}

@inproceedings{cavanna2015geometric,
	author = {Cavanna, Nicholas J. and Jahanseir, Mahmoodreza and Sheehy, Donald R.},
	booktitle = {Proceedings of the 27th Canadian Conference on Computational Geometry ({CCCG} 2015)},
	title = {A Geometric Perspective on Sparse Filtrations},
	url = {https://donsheehy.net/research/cavanna15geometric.pdf},
	year = {2015}}

@inproceedings{choudhary2019digitization,
	author = {Choudhary, Aruni and Kerber, Michael and Raghvendra, Sharath},
	booktitle = {Proceedings of the Thirtieth Annual {ACM}--{SIAM} Symposium on Discrete Algorithms ({SODA} 2019)},
	doi = {10.1137/1.9781611975482.166},
	pages = {2675--2688},
	title = {Improved Topological Approximations by Digitization},
	url = {https://arxiv.org/pdf/1812.04966},
	year = {2019}}

@inproceedings{dey2014computing,
	author = {Dey, Tamal K. and Fan, Fengtao and Wang, Yusu},
	booktitle = {Proceedings of the Thirtieth Annual Symposium on Computational Geometry ({SoCG} 2014)},
	doi = {10.1145/2582112.2582165},
	pages = {345--354},
	title = {Computing Topological Persistence for Simplicial Maps},
	url = {https://arxiv.org/pdf/1208.5018},
	year = {2014}}

@inproceedings{sheehy2021delaunay,
	author = {Sheehy, Donald R.},
	booktitle = {Proceedings of the 37th International Symposium on Computational Geometry ({SoCG} 2021)},
	doi = {10.4230/LIPIcs.SoCG.2021.58},
	pages = {58:1--58:16},
	series = {Leibniz International Proceedings in Informatics ({LIPIcs})},
	title = {A Sparse {Delaunay} Filtration},
	url = {https://donsheehy.net/research/sheehy21sparse.pdf},
	volume = {189},
	year = {2021}}

@misc{blaser2018filtered,
	archiveprefix = {arXiv},
	author = {Blaser, Nello and Brun, Morten},
	eprint = {1810.02149},
	note = {arXiv:1810.02149},
	primaryclass = {math.AT},
	title = {Sparse Filtered Nerves},
	url = {https://arxiv.org/pdf/1810.02149},
	year = {2018}}

@misc{lesnick2024nerve,
	archiveprefix = {arXiv},
	author = {Lesnick, Michael and McCabe, Kenneth},
	eprint = {2406.07679},
	note = {arXiv preprint},
	primaryclass = {math.AT},
	title = {Nerve Models of Subdivision Bifiltrations},
	url = {https://arxiv.org/pdf/2406.07679},
	year = {2024}}

@article{oudot14zigzag,
	author = {Steve Y. Oudot and Donald R. Sheehy},
	doi = {10.1007/s10208-014-9219-7},
	issn = {1615-3375},
	journal = {Foundations of Computational Mathematics},
	language = {English},
	pages = {1--36},
	publisher = {Springer US},
	title = {Zigzag Zoology: Rips Zigzags for Homology Inference},
	url = {http://dx.doi.org/10.1007/s10208-014-9219-7},
	year = {2014}}

@article{botnan14approximating,
	author = {Magnus Bakke Botnan and Gard Spreemann},
	journal = {Applicable Algebra in Engineering, Communication and Computing},
	note = {arXiv:1403.0533},
	number = {1},
	pages = {73--101},
	title = {Approximating Persistent Homology in {E}uclidean Space Through Collapses},
	volume = {26},
	year = {2015}}

@article{kruskal1963number,
	author = {Kruskal, Joseph B},
	journal = {Mathematical optimization techniques},
	pages = {251--278},
	title = {The number of simplices in a complex},
	volume = {10},
	year = {1963}}

@book{chazal16structure,
	author = {Fr\'{e}d\'{e}ric Chazal and Vin de Silva and Marc Glisse and Steve Oudot},
	publisher = {Springer International Publishing},
	series = {Springer Briefs in Mathematics},
	title = {The Structure and Stability of Persistence Modules},
	year = {2016}}

@book{munkres84elements,
	author = {James R. Munkres},
	publisher = {Addison-Wesley},
	title = {Elements of Algebraic Topology},
	year = {1984}}

@inproceedings{krauthgamer2004navigating,
	author = {Krauthgamer, Robert and Lee, James R},
	booktitle = {SODA},
	pages = {798--807},
	title = {Navigating nets: simple algorithms for proximity search.},
	volume = {4},
	year = {2004}}

@inproceedings{chubet2023proximity,
	author = {Chubet, Oliver and Parikh, Parth and Sheehy, Donald R and Sheth, Siddharth},
	booktitle = {Symposium on Simplicity in Algorithms (SOSA)},
	organization = {SIAM},
	pages = {332--342},
	title = {Proximity search in the greedy tree},
	year = {2023}}

@book{dey2022computational,
	author = {Dey, Tamal Krishna and Wang, Yusu},
	publisher = {Cambridge University Press},
	title = {Computational topology for data analysis},
	year = {2022}}

@article{ctralie2018ripser,
	author = {Christopher Tralie and Nathaniel Saul and Rann Bar-On},
	doi = {10.21105/joss.00925},
	journal = {The Journal of Open Source Software},
	month = {Sep},
	number = {29},
	pages = {925},
	publisher = {The Open Journal},
	title = {{Ripser.py}: A Lean Persistent Homology Library for Python},
	url = {https://doi.org/10.21105/joss.00925},
	volume = {3},
	year = {2018}}

@incollection{bauer20persistence,
	author = {Bauer, Ulrich and Lesnick, Michael},
	booktitle = {Topological Data Analysis},
	pages = {67--96},
	publisher = {Springer},
	title = {Persistence diagrams as diagrams: A categorification of the stability theorem},
	year = {2020}}

@article{bauer2021ripser,
	author = {Ulrich Bauer},
	doi = {10.1007/s41468-021-00071-5},
	fjournal = {Journal of Applied and Computational Topology},
	issn = {2367-1726},
	journal = {J. Appl. Comput. Topol.},
	mrclass = {55N31 (55-04)},
	mrnumber = {4298669},
	number = {3},
	pages = {391--423},
	title = {Ripser: efficient computation of {V}ietoris-{R}ips persistence barcodes},
	url = {https://doi.org/10.1007/s41468-021-00071-5},
	volume = {5},
	year = {2021}}

@article{clemot2025delaunay,
	author = {Cl{\'e}mot, Matt{\'e}o and Digne, Julie and Tierny, Julien},
	journal = {arXiv preprint arXiv:2512.17382},
	title = {Delaunay-Rips filtration: a study and an algorithm},
	year = {2025}}

@misc{mccabe2026lower,
	archiveprefix = {arXiv},
	author = {Kenneth McCabe},
	eprint = {2607.06524},
	note = {arXiv:2607.06524},
	primaryclass = {math.AT},
	title = {Lower Bounds for Approximating the Vietoris-Rips Filtration},
	url = {https://arxiv.org/abs/2607.06524},
	year = {2026}}

@book{gudhi2026,
	author = {{The GUDHI Project}},
	edition = {3.13.0},
	publisher = {GUDHI Editorial Board},
	title = {GUDHI User and Reference Manual},
	url = {https://gudhi.inria.fr/doc/3.13.0/},
	year = {2026}}

\appendix
\section{Metric Lemmas}\label{sec:metric_lemmas}

\coveragetodistortion*

\begin{proof}
    Fix any $\alpha > 0$.
    To bound the distortion, we bound the maximum length of an edge that can appear in $\tau_\alpha(G_\alpha)$.
    First, we observe that the definition of covering immediately implies that for any vertex $x$, the maximum edge length in $\tau_\alpha(x)$ is at most $c\alpha$ and is therefore less than $(1+2c)\alpha$.
    It will therefore suffice for us to bound the edge lengths in the trace of any edge in $G_\alpha$.

    Let $uv$ be any edge in $G_\alpha$ and let $xy$ be any edge in $\tau_{\alpha}(uv)$.
    That is, $xy = \pi_\gamma(uv)$ for some $\gamma\le \alpha$.
    \begin{align*}
        \dist(x,y) 
            &= \dist(\pi_\gamma(u), \pi_\gamma(v))
            \;\le\; \dist(\pi_\gamma(u), u) + \dist(u,v) + \dist(v, \pi_\gamma(v))\\
            &\le \alpha + 2c\gamma
            \;\le\; (1+2c)\alpha.
    \end{align*}
    
    Now, assume $c<\frac{1}{2}$.
    Fix any $\alpha\ge 0$ and let $\beta = \frac{\alpha}{1-2c}$.
    To bound the delay, it suffices to show that for any pair $xy$ such that $\dist(x,y)\le \alpha$, we have $\dist(\pi_\beta(x),\pi_\beta(y))\le \beta$.
    Using the triangle inequality and the definition of covering, we derive the bound as follows.
    \begin{align*}
        \dist(\pi_{\beta}(x),\pi_{\beta}(y))
            & \le \dist(\pi_\beta(x), x) + \dist(x,y) + \dist(y, \pi_\beta(y))\\
            &\le c\beta + \alpha + c\beta\\
            &= c\beta + (1 - 2c)\beta + c\beta\\
            &= \beta.
            \qedhere
    \end{align*}
\end{proof}

\section{A Vietoris-Rips Sparsifier for Doubling Metrics}
\label{sec:sparsification-doubling-metrics}

In this section, we present a combinatorial sparsifier for intrinsically low-dimensional metric spaces.
Although, prior constructions give the same asymptotic size bounds, the sparse filtration here has three main advantages:
\begin{enumerate}
    \item The sparse filtration is a clique filtration.  Most prior work generated unions of clique complexes~\cite{sheehy2013linear} or other nerve complexes~\cite{cavanna2015geometric}.
    \item There is no need to perturb the metric.  Prior methods modified distances everywhere locally to patch topological errors introduced by the sparsification.
    \item As we will show in Section~\ref{sec:sparse-degree-rips}, this sparse filtration will extend easily to bifiltrations, giving guaranteed approximation of the degree-Rips filtration in doubling metrics with a linear number of distinct simplices.
\end{enumerate}

\subsection{Doubling Metrics and Greedy Trees}

\paragraph*{Doubling Metrics}

Let $(X,\dist)$ be a metric space.
The \emph{doubling dimension} of $X$ is the smallest integer $\ddim$ such that any metric ball in $X$ can be covered with $2^\ddim$ balls of half the radius.
A subset $A \subseteq X$ is \emph{$r$-separated} if $\dist(x,y) \ge r$ for any distinct $x,y \in A$.
\begin{lemma}[Standard Packing Bounds in Doubling Metrics~\cite{krauthgamer2004navigating}]\label{lem:doubling-metrics-packing-bound}
    Let $(X,\dist)$ be a metric with doubling dimension $\ddim$.
    If $A \subseteq X$ is $r$-separated and can be covered by a ball of radius $R$, then $|A| \le \left(\frac{4R}{r}\right)^\ddim$.
\end{lemma}
\paragraph*{Greedy Trees}

Let $P = (p_0,p_1,\dots,p_{n-1})$ be a sequence of $n$ distinct points in a metric space with distance $\dist$.
The \emph{i-th prefix} of $P$ is the set $P_i = \{p_0, \dots, p_{i-1}\}$ that contains the first $i$ points of $P$.
For constant $\alpha > 1$, the sequence $P$ is an \emph{$\alpha$-greedy permutation} if for all $i$, we have $\dist(p_i, P_i) \ge \frac{1}{\alpha}\max_{q\in P}\dist(q,P_i)$.
The point $p_0$ is called the \emph{root}.
The \emph{parent mapping} $\parent: P\setminus\{p_0\} \to P$ maps each non-root point $p_i$ to a point in the prefix $P_i$ such that $\dist(p_i, T(p_i)) \le \alpha \dist(p_i, P_i)$.
The \emph{insertion distance} of a non-root point $p$ is the distance to the parent $\parent(p)$ and we define the insertion distance of $p_0$ as $\infty$.
$\parent$ is an $\alpha$-scaling parent map if the insertion distance of a non-root point $p$ is at most $\frac{1}{\alpha}$-times that of its parent.
\begin{definition}\label{def:greedy-tree}
A \emph{greedy tree} is a $2$-scaling parent mapping of a $2$-greedy permutation.\footnote{In the work of  Chubet, Parikh, Sheth, and Sheehy~\cite{chubet2023proximity} greedy trees are defined more generally, but for the purposes of this paper, this definition suffices.}
\end{definition}
\begin{lemma}[Packing Property of the Greedy Tree~\cite{chubet2023proximity}]\label{lem:greedy-tree-packing}
    Let $T$ be a greedy tree on $P$.
    Let $A \subseteq P$ such that $\delta$ is the minimum insertion distance of any point in $A$.
    Then $A$ is $\frac{\delta}{4}$-separated.
\end{lemma}

\subsection{The Greedy Sparsifier}

Let $(P,\dist)$ be a finite metric space in general position with doubling dimension $\ddim$.
Fix a constant $\delta \in \left(0,\frac{1}{4}\right)$.
The \emph{greedy sparsifier} $\pi$ is constructed using the greedy tree, setting the merge time of each point $x$ to be $\frac{1}{\delta}$ times the distance from $x$ to its parent.

If the desired approximation is $1+\e$, we set $\delta = \frac{\e}{4(1+\e)}$.
The following lemmas show that the resulting greedy sparsifier has delay and distortion at most $1+\e$.
The first step is to bound the distance from a point to its projection.

\begin{lemma}\label{lem:greedy_covering}
    The greedy sparsifier $\pi$ has covering at most $2\delta$.
\end{lemma}

\begin{proof}
    If $\alpha < m(x)$, we are done because $\dist(x,\pi_\alpha(x)) = 0$.
    So, assume that $\alpha \ge m(x)$.
    Let $q$ be the point such that $q\pi_\alpha(x)$ is the last edge in the path from $x$ to $\pi_\alpha(x)$ in the greedy tree.
    That is, $\pi_\alpha(x)$ is the parent of $q$.
    It follows that $m(q) \le \alpha$ (by Definition~\ref{def:sparsifier}).
    The distance from $q$ to its parent in the greedy tree is $\dist(q,\pi_\alpha(x)) \le \delta\alpha$.
    The scaling property of the greedy tree (Definition~\ref{def:greedy-tree}) ensures that the edges decrease in length by at least half at each step down the tree.
    Therefore, by the triangle inequality, the total distance $\dist(x,\pi_\alpha(x))$ is at most $2\delta\alpha$.    
\end{proof}

We can now restate and prove the theorem from Section~\ref{sec:sparsifier-framework}.

\sparsedoubling*

\begin{proof}
    Lemmas~\ref{lem:greedy_covering} and~\ref{lem:bounds_from_covering} imply the distortion of the greedy sparsifier is at most $1+4\delta$ and delay is at most $\frac{1}{1-4\delta}$.
    These are both at most $1+\e$.
    So, Theorem~\ref{thm:interleaving} implies that the sparse filtration is $\left(1+\e, 1+\e\right)$-interleaved in clique homology with the Vietoris-Rips filtration.

    To bound the number of edges in the sparse filtration, we employ the standard strategy of ordering the points by merge time and bounding the number of neighbors of larger merge time.
    Then, each edge is counted from the side with the earlier merge time.
    Fix $x$.
    The merge times in the greedy sparsifier are determined by the insertion distances and therefore, by the packing property of the greedy tree (Lemma~\ref{lem:greedy-tree-packing}), the set of points with merge time at least $m(x)$ are all $\delta m(x)/4$-separated.
    No edges containing $x$ are added after time $m(x)$.
    So by the distortion bound, the neighbors of $x$ are all within $(1+\e)m(x)$.
    The standard packing bound in doubling metrics (Lemma~\ref{lem:doubling-metrics-packing-bound}) implies that every vertex contributes at most
    \[
        \left(\frac{4(1+\e)m(x)}{\delta m(x)/4}\right)^\ddim = \left(\frac{1}{\e}\right)^{O(\ddim)}
    \]
    edges.
    The bound on $p$-simplices follows by considering all subsets of $p$ of these neighbors.
\end{proof}

\end{document}